\documentclass[12pt,a4paper]{article}

\usepackage{bm}

\usepackage{amsmath}
\usepackage{amsfonts}
\usepackage{amssymb}

\usepackage{graphicx}

\newcommand{\CC}{\mathbb{C}}
\newcommand{\ZZ}{\mathbb{Z}}

\newcommand{\ol}{\overline}
\newcommand{\wt}{\widetilde}

\def\tr{\mathop{\rm tr}\nolimits}

\def\diag{\mathop{\rm diag}\nolimits}
\def\Pexp{\mathop{\rm PE}\nolimits}

\begin{document}
%titlepage
\begin{titlepage}
\title{
\vspace{-1.5cm}
\begin{flushright}
{\normalsize TIT/HEP-715\\ December 2026}
\end{flushright}
\vspace{1.5cm}
\LARGE{Line operators for tubular D3-branes}}
\author{
Yosuke {\scshape Imamura$^1$\footnote{E-mail: imamura@phys.sci.isct.ac.jp}},
Akihiro {\scshape Sei$^2$\footnote{E-mail: a.sei@th.phys.sci.isct.ac.jp}},
and
Xingchen {\scshape Zou$^3$\footnote{E-mail: x.zou@th.phys.sci.isct.ac.jp}}
\\
\\
{\itshape $^1$$^2$$^3$Department of Physics, Institute of Science Tokyo,} \\ {\itshape Tokyo 152-8551, Japan}}

\date{}
\maketitle
\thispagestyle{empty}

%abstract
\begin{abstract}
We discuss the AdS/CFT correspondence
between type IIB string theory on $AdS_5\times S^5$ and four-dimensional ${\cal N}=4$ supersymmetric Yang-Mills theory
with gauge group $G=U(N)$,
focusing on a tubular D3-brane
wrapped on $AdS^2\times S^2$.
It is often claimed that a tubular D3-brane with $k$ units of electric flux
on its worldvolume
corresponds
to a Wilson line operator
in the rank-$k$ totally symmetric representation.
However, the superconformal index of the fluctuations
on the D3-brane does not match the line operator index
for the symmetric representation.
We first search for a Wilson line operator
whose index reproduces the tubular D3-brane index and
prove a no-go theorem excluding this possibility.
We then turn to another possibility
involving 't Hooft line operators.
We find that the contribution of
the bare 't Hooft line operator with GNO charge $(k,0,\ldots,0)$,
obtained by neglecting the monopole bubbling effect,
reproduces the tubular D3-brane index in the
large-$N$ limit including D1-brane corrections.
We also propose a giant graviton expansion for finite-$N$ corrections
and verify it numerically for small giant graviton wrapping numbers.
However, the expansion fails when the total giant graviton
wrapping number reaches $2k$.
We also generalize our analysis to configurations involving multiple concentric tubular D3-branes.
\end{abstract}
\end{titlepage}
\tableofcontents
%%%%%%%%%%%%%%%%%%%%%%%%%%%%%%%%%%%%%%%%%%%%%%%%%%%%%%%%%%%%%%%%

\section{Introduction}
The AdS/CFT correspondence \cite{Maldacena:1997re,Gubser:1998bc,Witten:1998qj}
plays a central role in recent developments in quantum field theory
and quantum gravity.
Although it has not yet been rigorously proved,
it has provided a variety of insights
that would have been difficult
to obtain by other methods.
An important step toward a deeper understanding
of the AdS/CFT correspondence is
to establish the dictionary between
observables on the AdS and CFT sides.

In this paper, we revisit the proposed holographic correspondence
between tubular D3-branes and Wilson line operators
in totally symmetric representations.
We focus on a discrepancy between
the index of D3-brane fluctuations
and the index of Wilson lines in totally symmetric representations.
We then investigate alternative line operators whose
indices reproduce the D3-brane result.

We consider half-BPS Wilson line operators
in ${\cal N}=4$ supersymmetric Yang-Mills theory with gauge group $U(N)$.
A Wilson line operator in an irreducible representation
$R$ of $U(N)$ is defined by
\begin{align}
W_R=\tr_R\left[{\rm P} \exp i\oint_C A \right],
\end{align}
where $A$ is an appropriate
combination of the
gauge potential and adjoint scalar fields.
Several brane realizations have been proposed.
A Wilson line in the fundamental representation
is realized by a fundamental string whose worldsheet ends
on the curve $C$ at the conformal boundary \cite{Maldacena:1998im,Rey:1998ik}.
Half-BPS configurations of D3-branes \cite{Drukker:2005kx}
and D5-branes \cite{Yamaguchi:2006tq} in $AdS_5\times S^5$
have also been proposed
as holographic duals of line operators,
and these configurations have been generalized to systems
involving multiple branes \cite{Gomis:2006im,Gomis:2006sb}.

\begin{figure}[htb]
\centering
\includegraphics{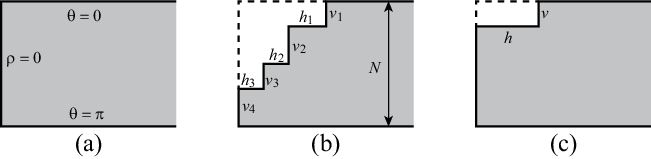}
\caption{Base spaces of bubbling geometries.
(a) The geometry without brane insertions.
(b) A bubbling geometry characterized by a general Young diagram.
(c) A bubbling geometry corresponding to a rectangular Young diagram.}\label{bubbling.eps}
\end{figure}

All these brane configurations preserve
the same subgroup of
the isometry group of $AdS_5\times S^5$:
\begin{align}
SO(2,1)\times SO(3)\times SO(5)\subset SO(2,4)\times SO(6).
\label{symmetry}
\end{align}
To make this symmetry manifest,
we use a coordinate system
in which the metric takes the form
\begin{align}
ds^2=(\cosh^2\rho ds_{AdS_2}^2
+d\rho^2
+\sinh^2\rho d\Omega_2^2)
+(d\theta^2+\sin^2\theta d\Omega_4^2),
\end{align}
where we set the AdS radius to be $1$.
The terms in the first and second parentheses give
the metrics on $AdS_5$ and $S^5$, respectively.
With this coordinate system,
the worldsheet of the fundamental string is
given by $(\rho,\theta)=(0,0)$,
while D5-brane and D3-brane configurations
are given by $(\rho,\theta)=(0,\theta_{\rm D5})$
and $(\rho,\theta)=(\rho_{\rm D3},0)$,
respectively.
It is convenient to regard the geometry
as an $AdS_2\times S^2\times S^4$ fibration over
a two-dimensional base space $\Sigma$.
Before taking into account the backreaction of the inserted branes,
$\Sigma$ is a semi-infinite strip
parameterized by
$\rho\geq0$ and $0\leq\theta\leq\pi$ (Figure \ref{bubbling.eps} (a)).
The boundary of $\Sigma$ consists of two types of segments:
an $S^2$-shrinking segment at $\rho=0$ and
$S^4$-shrinking segments at $\theta=0$ and $\theta=\pi$.
D3- and D5-branes realizing line operators
are inserted on $S^4$-shrinking and $S^2$-shrinking
segments of the boundary of $\Sigma$, respectively.

Classical supergravity solutions incorporating
the backreaction of the inserted branes have also
been constructed \cite{Yamaguchi:2006te,Lunin:2006xr,DHoker:2007mci}.
Although we will not use bubbling geometries,
they are useful to classify brane configurations for line operators.
As a result of the backreaction
of an inserted brane,
the corresponding point on the boundary of $\Sigma$
is replaced by a new segment.
Consequently,
we can construct solutions represented by
a base space $\Sigma$ whose boundary consists
of two semi-infinite segments and an odd number of finite segments.
By representing the $S^4$-shrinking and $S^2$-shrinking segments as horizontal and
vertical segments,
respectively,
and assigning their lengths according to
the numbers of
RR fluxes passing through the corresponding $3$- and $5$-cycles,
we obtain a schematic representation of $\Sigma$
as a strip with a Young diagram removed (Figure \ref{bubbling.eps} (b)) \cite{Hatsuda:2023iof}.
In this way,
the solutions are labeled by Young diagrams,
and the decompositions of the diagrams into rows and columns
correspond to realizations in terms of D3-branes and D5-branes,
respectively.
For example, the solution specified by a rectangular Young diagram with horizontal and vertical dimensions
$h$ and $v$, respectively (Figure \ref{bubbling.eps} (c)),
can be regarded as a stack of $h$ D5-branes or a stack of $v$ D3-branes.
Such an ambiguity in the brane interpretation is a common
feature of bubbling geometries \cite{Lin:2004nb}.
Although a solution can formally be interpreted
in either of the two ways,
when $h$ and $v$ are
very different
in magnitude, one description is more natural
than the other in the large-$N$ limit.
For $h=1$ and $v\gg 1$,
the configuration is described by
a single D5-brane with worldvolume $AdS_2\times S^4$,
whereas for $v=1$ and $h\gg1$, it is described by a single D3-brane
with worldvolume $AdS_2\times S^2$.
We call these branes a tubular D5-brane and a tubular D3-brane.

Young diagrams are also used to label
irreducible representations of $U(N)$.
In the following, we use partitions to describe Young diagrams.
The labeling of bubbling geometries by partitions
seems to parallel the labeling of irreducible representations
associated with Wilson lines \cite{Gomis:2008qa}.
This observation suggests that
a bubbling geometry labeled by a partition $\lambda$,
or the corresponding brane configuration,
may correspond to a Wilson line in the
irreducible representation $R_\lambda$.
In particular, this rule relates a tubular D5-brane and a tubular D3-brane
to Wilson loops in totally antisymmetric and totally symmetric representations, respectively.

Brane constructions of line operators
associated with tubular D5-branes and tubular D3-branes
were proposed in \cite{Gomis:2006sb,Gomis:2006im}
using
open strings in D3-D5 and D3-D3 systems, respectively.
For the D3-D5 system,
corresponding to a tubular D5-brane,
the open-string ground state is fermionic,
and the resulting massive probe particle transforms in
the totally antisymmetric representation $A_k$.
The symmetry of the tubular D5-brane configuration
under $k\leftrightarrow N-k$ also supports this identification.
For the D3-D3 system,
it was argued in \cite{Gomis:2006sb,Gomis:2006im} that
tubular D3-branes correspond to Wilson loops in totally symmetric representations,
based on an analysis of the degrees of freedom on the D3-branes.

These arguments seem to suggest a correspondence between a
tubular D3-brane and a Wilson line in the totally symmetric representation $S_k$.
However, as we will see below, the line operator index
for the symmetric representation does not agree with the index
of fluctuations on a tubular D3-brane.
This discrepancy motivates us to reconsider
the proposed holographic identification from the viewpoint of superconformal indices.
Previous tests of the correspondence based on
Wilson loop observables can be found in
\cite{Drukker:2005kx,Yamaguchi:2006tq,Gomis:2008qa,Erickson:2000af,Drukker:2000rr,Yamaguchi:2007ps,Pestun:2007rz}.

To investigate the relation between branes and corresponding line operators,
we use the superconformal index \cite{Romelsberger:2005eg,Kinney:2005ej},
taking a special limit of fugacities \cite{Gadde:2011uv}
compatible with the symmetry preserved by
line operator insertions.
The index with BPS line operator insertions
\cite{Dimofte:2011py,Gang:2012yr,Drukker:2015spa,Hatsuda:2023iwi,Guo:2023mkn,Hatsuda:2023imp}
is defined by
\begin{align}
I(x,y)=\tr[(-1)^Fq^Jx^{R_x}y^{R_y}],
\label{indexdef}
\end{align}
where $J$ is the Cartan generator of the
$SO(3)$ factor in (\ref{symmetry}),
and $R_x$ and $R_y$ are Cartans of the $SO(5)$ factor.
The fugacities are constrained by
\begin{align}
q=xy,
\end{align}
and the index is a function of two independent variables $x$ and $y$.
We also use variables $t$ and $u$ related to $x$ and $y$ by
\begin{align}
x=tu,\quad
y=tu^{-1}.
\end{align}
The index
(\ref{indexdef}) with
Wilson line insertions
can be calculated using
the matrix integral
\begin{align}
\langle W_P\ol W_{P'}\rangle_{U(N)}
=
\int_{U(N)} dU
\Pexp(f_{\rm vec}\chi_{\rm adj}(U))P(U)P'(U^{-1}),
\label{iformula}
\end{align}
where $\int_{U(N)} dU$ denotes the Haar measure on $U(N)$,
normalized by $\int_{U(N)} dU=1$.
$\Pexp$ is the plethystic exponential defined by
\begin{align}
\Pexp f(\cdot)
=\exp\left(
\sum_{m=1}^\infty\frac{1}{m}f(\cdot^m)
\right).
\label{pexpdef}
\end{align}
$f_{\rm vec}$ is the letter index of the ${\cal N}=4$ vector multiplet:
\begin{align}
f_{\rm vec}=1-\frac{(1-x)(1-y)}{1-q}.
\label{fvec}
\end{align}
In a diagonal gauge with $U=\diag(z_1,\ldots,z_N)$,
(\ref{iformula}) can be rewritten as
\begin{align}
\langle W_P\ol W_{P'}\rangle_{U(N)}
=
\frac{1}{N!}\int\prod_{a=1}^N\frac{dz_a}{2\pi iz_a}
\Pexp\big[N+(f_{\rm vec}-1)\chi_{\rm adj}(z)\big]P(z)P'(z^{-1}).
\label{iformula2}
\end{align}

In the large-$N$ limit, the index without line insertions, $I_{U(N)}$,
agrees with the index of supergravity fluctuation modes \cite{Kinney:2005ej}:
\begin{align}
I_{U(\infty)}=\langle 1\rangle_{U(\infty)}=I_{\rm sugra}=\Pexp i_{\rm sugra},
\end{align}
where $i_{\rm sugra}$ is the letter index of the supergravity multiplet in the bulk
\begin{align}
i_{\rm sugra}=\frac{x}{1-x}+\frac{y}{1-y}-\frac{q}{1-q}.
\end{align}
The line operator index for the fundamental representation
can also be reproduced on the AdS side.
In the large-$N$ limit,
it agrees with the product of the bulk contribution $I_{\rm sugra}$ and
the contribution of the fundamental string $I_{\rm F1}$ \cite{Gang:2012yr}.
\begin{align}
\langle W_{\rm fund}\ol W_{\rm fund}\rangle_{U(\infty)}=I_{\rm sugra}I_{\rm F1}.
\label{ffbar}
\end{align}
$I_{\rm F1}$ is given by
\begin{align}
I_{\rm F1}
=\Pexp i_{\rm F1}
=\frac{1-q}{(1-x)(1-y)}
=1+\frac{x}{1-x}+\frac{y}{1-y},
\label{if1}
\end{align}
where $i_{\rm F1}$ is the letter index of the fluctuation modes
on the fundamental string \cite{Faraggi:2011bb}
\begin{align}
i_{\rm F1}=x+y-q.
\label{letterf1}
\end{align}

The index for a tubular D5-brane
was calculated on the AdS side in \cite{Gang:2012yr}
based on the mode analysis in
\cite{Faraggi:2011bb,Faraggi:2011ge}.
The index is given by
\begin{align}
I_{\rm D5}=\Pexp i_{\rm D5},\quad
i_{\rm D5}=I_{\rm F1}-1=\frac{1-q}{(1-x)(1-y)}-1=\frac{x}{1-x}+\frac{y}{1-y}.
\label{id5andif1}
\end{align}
This result was compared with the line operator index
for the rank-$k$ totally antisymmetric
representation in \cite{Gang:2012yr},
and agreement was found
in the large-$N$ and large-$k$ limit.
\begin{align}
\lim_{k\rightarrow\infty}\langle W_{A_k}\ol W_{A_k}\rangle_{U(\infty)}=I_{\rm sugra}I_{\rm D5}.
\label{akandd5}
\end{align}
The finite-$N$ corrections
can also be reproduced
on the AdS side by contributions from
disk D3-branes ending on the tubular D5-brane \cite{Imamura:2024pgp}.

Equation
(\ref{akandd5}) can be derived on the gauge theory side as follows.
In general, the line operator index counts
composite BPS operators consisting of dynamical fields
in the theory and external operators $q$ and $\bar q$
transforming in the
representations $R$ and $\ol R$, respectively.
In the large-$N$ limit, a composite operator factorizes into
an arbitrary number of trace operators constructed from adjoint dynamical fields
and a mesonic operator consisting of $q$ and $\bar q$, with dynamical adjoint fields
sandwiched between them.
The trace operators give the contribution $I_{\rm sugra}$,
and the mesonic operators give the brane contribution.
For example, for the fundamental representation $R={\rm fund}$,
$I_{\rm F1}$ comes from operators
of the form
\begin{align}
\ol q_i{\cal O}^i{}_jq^j,
\end{align}
where $i$ and $j$ are fundamental indices of the gauge group $U(N)$,
and ${\cal O}^i{}_j$ is a product of an arbitrary number of adjoint fields and their derivatives.

Similarly,
for the totally antisymmetric representation $A_k$,
the external quark and antiquark operators
carry $k$ antisymmetric indices,
and
the index counts operators of the form
\begin{align}
\ol q_{i_1\cdots i_k}
{\cal O}_{(1)}^{i_1}{}_{j_1}\cdots
{\cal O}_{(k)}^{i_k}{}_{j_k}
q^{j_1\cdots j_k},
\label{mesonicops}
\end{align}
where each ${\cal O}_{(r)}^i{}_j$ ($r=1,\ldots,k$) is
a product of adjoint fields.
In the large-$k$ limit,
only finitely many of these operators
can be nontrivial if the resulting term
is to have finite order in the fugacities.
Let ${\cal O}'$ denote a nontrivial operator
other than the identity operator.
The general form of an operator contributing to
the index in the large-$k$ limit is
\begin{align}
\ol q_{i_1\cdots i_n i_{n+1}\cdots}
{\cal O}'^{i_1}_{(1)}{}_{j_1}\cdots
{\cal O}'^{i_n}_{(n)}{}_{j_n}
q^{j_1\cdots j_ni_{n+1}\cdots},
\end{align}
where $n$ is an arbitrary finite integer.
In other words,
the composite operator is obtained by inserting an arbitrary number
of nontrivial operators ${\cal O}'$ between $\ol q$ and $q$.
Furthermore, permutations of the inserted operators
do not change the composite operator because of the
total antisymmetry of the external indices.
Therefore, the index of mesonic operators
is given by the plethystic exponential of the letter index
of ${\cal O}'$, which is given by (\ref{id5andif1}).

Next, let us consider a tubular D3-brane \cite{Drukker:2005kx}.
The fluctuation modes on a tubular D3-brane were analyzed in \cite{Faraggi:2011bb},
and the corresponding index is
\begin{align}
I_{\rm D3}=\Pexp i_{\rm D3},\quad
i_{\rm D3}=1-\frac{(1-x)(1-y)}{1-q}.
\label{letterd3}
\end{align}
See also Appendix B of \cite{Imamura:2024pgp}.
Interestingly,
this is the same as the
letter index of the ${\cal N}=4$ vector multiplet (\ref{fvec}).
Naively, we expect (\ref{letterd3}) to reproduce
the line operator index
for the rank-$k$ totally symmetric representation $S_k$:
\begin{align}
\lim_{k\rightarrow\infty}
\langle W_{S_k}\ol W_{S_k}\rangle_{U(\infty)}
\stackrel{?}{=}I_{\rm sugra}I_{\rm D3}.
\label{largeksk}
\end{align}
Interestingly,
this relation does not hold.
For the symmetric representation,
the line operator index counts operators of the form (\ref{mesonicops}),
with quark and antiquark operators carrying symmetric indices.
Although the symmetry properties of the indices
differ from those in the antisymmetric case,
this does not affect the index,
because the signs arising from permutations of the inserted operators
cancel between $q$ and $\ol q$.
Therefore, the index is identical to that of the antisymmetric line
\cite{Hatsuda:2023iwi,Hatsuda:2023imp}.
\begin{align}
\langle W_{S_k}\ol W_{S_k}\rangle_{U(\infty)}
=\langle W_{A_k}\ol W_{A_k}\rangle_{U(\infty)}.
\label{ssaa}
\end{align}
This implies that we cannot
directly identify a tubular D3-brane
with a symmetric Wilson line operator.
What, then, is the boundary dual of the tubular D3-brane?
This is the main question addressed in this paper.

In the next section, we explore the possibility
that it is described by a Wilson line operator.
In the discussion above, we compared the D3-brane index
with the indices of Wilson lines $W_{S_k}$ in the irreducible representation $S_k$.
We generalize $W_{S_k}$ to $W_P$, associated with an arbitrary symmetric polynomial $P$,
and search for a polynomial $P$ that reproduces the D3-brane index.
We prove a no-go theorem showing that
no such generalization
can reproduce the D3-brane index.

In Section \ref{monopole}, we compare the D3-brane index
with the index of a 't Hooft line operator
and find that the D3-brane index with flux number $k$ can be reproduced
by the contribution of the bare 't Hooft line operator with GNO charge $(k,0,\ldots,0)$
without including
corrections due to monopole bubbling \cite{Gomis:2011pf,Ito:2011ea,Gang:2012yr}.
We show that, in the large-$k$ limit, the bare monopole index
agrees with $I_{\rm D3}I_{\rm sugra}$.
Furthermore, the finite-$k$ corrections
to the bare monopole index are
reproduced by including the contributions of D1-branes
investigated in \cite{Imamura:2025fqa}.

In Section \ref{finiten.sec},
we propose a giant graviton expansion
that expresses finite-$N$ corrections in terms of contributions
from giant gravitons,
namely D3-branes wrapping three-cycles in $S^5$,
and perform numerical checks.
In the cases we have examined,
the expansion correctly reproduces the gauge theory results
when the total giant graviton wrapping number is less than $2k$,
but fails for larger wrapping numbers.
The origin of this discrepancy remains unclear.

In Section \ref{multiple.sec},
we extend our analysis to configurations involving
multiple concentric tubular D3-branes
and propose a giant graviton expansion for the
corresponding bare 't Hooft line indices.

The last section is devoted to conclusions and discussion.

In the appendix,
we provide details of the analytic calculations of the giant graviton contributions.

%%%%%%%%%%%%%%%%%%%%%%%%%%%%%%%%%%%%%%%%%%%%%%%%%%%%%%%%%%%%%%%%%%%%%%%%%%%%%%%%%%
\section{An attempt with Wilson line operators}\label{nogo.sec}
Let us investigate whether the D3-brane index can be reproduced
by replacing $W_{S_k}$ in (\ref{largeksk})
with a more general Wilson line operator $W_P$.

Let us consider a D3-brane carrying $k$ units of electric flux on its worldvolume.
Although the index of D3-brane fluctuation modes does not depend on $k$ and
is expected to correspond to the line operator index
in the large-$k$ limit,
it was pointed out 
in \cite{Imamura:2025fqa} that
D1-branes suspended along the diameter of $S^2$ are BPS and contribute to the index.

\begin{figure}[htb]
\centering
\includegraphics{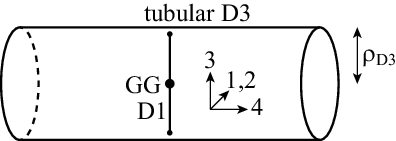}
\caption{A D1-brane stretched along a diameter of the $S^2$ wrapped by the tubular D3-brane,
together with a giant graviton (GG).
Giant gravitons contribute to the index only when $N$ is finite.}\label{branes.eps}
\end{figure}

Let us briefly review the result in \cite{Imamura:2025fqa}.
We label the two directions along $AdS_2$ by $0$ and $4$,
and the three transverse directions in $AdS_5$ by $1$, $2$, and $3$.
The tubular D3-brane extends along $4$,
and its cross section is an $S^2$ in the $123$ directions (Figure \ref{branes.eps}).
A D1-brane
attached to the tubular D3-brane at $\rho=\rho_{\rm D3}$ and
stretched along a diameter of $S^2$ along the $3$-direction
is BPS and contributes to the index.
The classical quantum numbers of a D1-brane
give the factor $q^k$.
The fluctuation modes on the D1-brane
were investigated in \cite{Imamura:2025fqa}.
There are two types of modes: bulk modes and boundary modes.
The bulk modes on the D1-brane are modes that are normalizable
in the infinite-length limit $\rho_{\rm D3}\rightarrow\infty$,
while the boundary modes are modes localized near the boundaries.
A detailed analysis shows that the bulk modes contribute $i_{\rm F1}$
to the letter index,
while the boundary modes at each end contribute $-i_{\rm F1}$.
In total,
the letter index for the D1-brane is
\begin{align}
i_{\rm D1}=i_{\rm F1}-2i_{\rm F1}=-i_{\rm F1}.
\label{bulkbdr}
\end{align}
Combining this with the classical factor $q^k$,
we obtain the contribution of a single D1-brane
\begin{align}
I_{{\rm D1},k}=\frac{q^k}{I_{\rm F1}}=q^k\frac{(1-x)(1-y)}{1-q}.
\label{d1index}
\end{align}
Since D1-branes are dynamical objects with finite energies,
we need to sum over their possible numbers,
giving the factor $\Pexp I_{{\rm D1},k}$.
Combining this factor with
$I_{\rm D3}$,
which accounts for the contributions from the fluctuation modes on the tubular D3-brane,
we obtain
\begin{align}
I_{{\rm D3},k}\equiv
I_{\rm D3}\Pexp(I_{{\rm D1},k})=\Pexp\left(1-(1+\cdots+q^{k-1})(1-x)(1-y)\right).
\label{id3kdef}
\end{align}
Note that the following relation holds for $k=1$:
\begin{align}
I_{{\rm D3},1}=I_{\rm F1}.
\end{align}
This is consistent with the fact that a tubular D3-brane
with one unit of flux can be identified with
a fundamental string,
and the corresponding Wilson line operator is $W_{\rm fund}$.

Now, let us return to the search for $W_P$ for $k\geq2$.
We consider the large-$N$ limit in this section.
The finite-$k$ corrections start at order $t^{2k}$:
\begin{align}
I_{{\rm D3},k}=I_{\rm D3}+{\cal O}(t^{2k}).
\end{align}
As a candidate line operator,
we consider a line operator $W_P$ associated with
a symmetric polynomial $P$.
We express the polynomial $P$ as a linear combination of
$p_{\lambda}$ with complex coefficients $c_{\lambda}$:
\begin{align}
P = \sum_{\lambda} c_{\lambda} p_{\lambda}.
\end{align}
We seek a set of coefficients $c_\lambda$ satisfying
the relation
\begin{align}
I_{{\rm D3},k}=\frac{1}{I_{\rm sugra}}\langle W_P \ol W_P\rangle_{U(\infty)}.
\label{d3kww}
\end{align}

The flux number $k$ of the D3-brane should correspond to the
degree of the polynomial $P(U)$.
This implies that polynomials contributing to $W$
must have degree $k$.
However, we do not impose this condition on
the partition sum.
Thus, we allow an arbitrary symmetric polynomial
as $P(U)$.
It will turn out shortly that even if we
allow an arbitrary $P(U)$,
we cannot satisfy the relation (\ref{d3kww}).

An advantage of using $p_\lambda$ rather than the Schur polynomials
is that they form an orthogonal basis of
the line operator index in the large-$N$ limit.
The line operator correlation function in
the large-$N$ limit is given by \cite{Hatsuda:2023iwi}
\begin{align}
\frac{1}{I_{\rm sugra}}
\langle W_{p_\lambda}\ol W_{p_{\lambda'}}\rangle_{U(\infty)}
=z_\lambda[I_{\rm F1}]_\lambda\delta_{\lambda,\lambda'}.
\label{ppcorr}
\end{align}
where
$[f]_\lambda$ is defined by
\begin{align}
[f(\cdot)]_\lambda=\prod_{i=1}^{\ell(\lambda)}f(\cdot^{\lambda_i}),
\end{align}
and
$z_\lambda$ is the number of permutations that commute with
a permutation of cycle type $\lambda$.
It is given by
\begin{align}
z_\lambda=\prod_{n=1}^\infty n^{m_n(\lambda)}m_n(\lambda)!,
\end{align}
where $m_n(\lambda)$ is the number of occurrences of $n$ in the partition $\lambda$.
The index for $W_P$ is given by
\begin{align}
\frac{1}{I_{\rm sugra}}\langle W_P \ol W_P\rangle_{U(\infty)}
=\sum_\lambda |c_{\lambda}|^{2} z_{\lambda} [I_{\rm F1}]_{\lambda},
\end{align}
Let us define weights $w_{\lambda} = |c_{\lambda}|^{2} z_{\lambda}$.
Because $z_{\lambda}$
is a strictly positive integer,
$w_{\lambda}$ is non-negative for all partitions $\lambda$.

To simplify the following arguments,
let us take the unrefined locus $x=y=t$.
We look for a set of coefficients $c_\lambda$ satisfying
\begin{align}
\sum_\lambda w_\lambda
[I_{\rm F1}]_{\lambda}
=I_{{\rm D3},k}
=I_{\rm D3}+{\cal O}(t^{2k}).
\label{comparison}
\end{align}
For $k\geq2$,
the first three terms of
the $t$-expansion of $I_{{\rm D3},k}$ are
\begin{align}
I_{{\rm D3},k} = 1 + 2t + t^{2} + {\cal O}(t^3).
\end{align}
We want to express this as a linear combination of $[I_{\rm F1}]_\lambda$.
Let us focus on the first three terms of $[I_{\rm F1}]_\lambda$.
They are given by
\begin{align}
[I_{\rm F1}]_{\lambda} = 1 + 2m_{1}(\lambda)t + (2m_{1}^{2}(\lambda) + 2m_{2}(\lambda))t^{2} + \mathcal{O}(t^{3}).
\end{align}

Matching the terms of order $t^0$ in
(\ref{comparison}) requires
\begin{align}
\sum_\lambda w_\lambda=1.
\label{t0term}
\end{align}
This equation implies that we can regard $w_\lambda$ as
a probability distribution over the partitions.
The comparison of the terms of order $t^1$ in
(\ref{comparison}) requires
\begin{align}
\sum_\lambda w_\lambda m_1(\lambda)=1.
\label{t1term}
\end{align}
Under our probability distribution,
this means that the average
of $m_1(\lambda)$ is exactly $1$.
The term of order $t^2$ on the
left-hand side of
(\ref{comparison}) is
\begin{align}
C:=\sum_\lambda w_{\lambda}(2m_{1}^{2}(\lambda) + 2m_{2}(\lambda))
\label{t2term}
\end{align}
and (\ref{comparison}) requires this to be $1$.
However, this is impossible
because $m_1(\lambda)^2\geq m_1(\lambda)$ and $m_2(\lambda)\geq0$
imply the inequality
\begin{align}
C\geq \sum_\lambda w_{\lambda}(2m_{1}(\lambda)+0)=2.
\end{align}
Therefore, it is impossible to realize $C=1$ while satisfying
(\ref{t0term}) and (\ref{t1term}),
and there is no symmetric polynomial $P$
satisfying (\ref{d3kww}) for $k\geq 2$.

%%%%%%%%%%%%%%%%%%%%%%%%%%%%%%%%%%%%%%%%%%%%%%%%%%%%%%
\section{Bare 't Hooft line operators}\label{monopole}
Since the approach considered in Section \ref{nogo.sec} fails,
we now explore an alternative.
As we mentioned above,
the letter index $i_{\rm D3}$ of D3-brane fluctuations
coincides with the vector multiplet letter index $f_{\rm vec}$
in the ${\cal N}=4$ theory.
Therefore, if the gauge symmetry $U(N)$
is somehow broken to $U(1)\times U(N-1)$, and
the W-bosons do not contribute to the index,
we obtain the desired index
$I_{U(1)}I_{U(\infty)}=I_{\rm D3}I_{\rm sugra}$ in the large-$N$, large-$k$ limit.
We therefore seek a line operator
that realizes this pattern of gauge symmetry breaking.
This condition is satisfied by the 't Hooft line operator $T_k$
with GNO charge
\begin{align}
\vec m\equiv (m_1,\ldots,m_N)=(k,0,\ldots,0).
\label{mcharge}
\end{align}

In general, we need to include the monopole bubbling effect \cite{Gomis:2011pf,Ito:2011ea,Gang:2012yr}
when calculating the
index with the insertion of 't Hooft line operators.
If the magnetic charge $\vec m$ is the highest weight
of a minuscule representation,
monopole bubbling does not occur,
and we can calculate
the index as the contribution of the bare monopoles.
However, in general, the magnetic charges of dynamical monopoles
screen the charge of the bare monopole,
and we need to take this screening effect into account.
This is the case for (\ref{mcharge}).
The charge (\ref{mcharge}) is the highest weight of the
rank-$k$ totally symmetric representation $S_k$.
The representation $S_k$ is not minuscule for $k\geq2$,
and we need to take into account the
bubbling effect.
S-duality suggests that after including the
bubbling effect, the 't Hooft
line index agrees with the Wilson line index
for the representation $S_k$, which does not agree with the D3-brane index.

Here, we deliberately neglect the bubbling effect and focus
only on the bare monopole contribution.
The index for the bare 't Hooft line operator $T$ with
magnetic charge $\vec m=(m_1,\ldots,m_N)$ is given by \cite{Gang:2012yr}
\begin{align}
I_{U(N),T}=\frac{1}{|W|}\int\prod_{a=1}^N\frac{dz_a}{2\pi iz_a}
\Pexp\big[N+(f_{\rm vec}-1)\chi^T_{\rm adj}(z)\big],
\label{monformula}
\end{align}
where $|W|$ is the order of the Weyl group of
the unbroken gauge symmetry,
and $\chi_{\rm adj}^T(U)$ is the modified character
\begin{align}
\chi_{\rm adj}^T(z)=\sum_{a,b=1}^Nq^{\frac{|m_a-m_b|}{2}}\frac{z_b}{z_a}.
\label{chimod}
\end{align}
Let us substitute the charge (\ref{mcharge}).
Among the $N^2$ combinations of $(a,b)$ in (\ref{chimod}),
$(1,1)$ and $(a',b')$ ($a',b'=2,\ldots,N$) correspond to the
unbroken gauge symmetry $U(1)$ and $U(N-1)$, respectively,
and $(1,b')$ and $(a',1)$ correspond to W-bosons.
If we perform the $U(N-1)$ integral first,
the result is independent of the $U(1)$ fugacity $z_1$,
so the $U(1)$ integral becomes trivial.
We can therefore set $z_1=1$
and treat the W-bosons as fields transforming
in the fundamental and antifundamental representations of $U(N-1)$.
The letter index can be decomposed into three contributions:
\begin{align}
i=f_{\rm vec}+i_W+i_{U(N-1)},
\label{fourparts}
\end{align}
where the first term corresponds to the $U(1)$ factor and
the remaining two terms are given by
\begin{align}
i_{U(N-1)}&=N-1+(f_{\rm vec}-1)\sum_{a',b'=2}^N\frac{z_{a'}}{z_{b'}},\nonumber\\
i_W&=q^{\frac{k}{2}}(f_{\rm vec}-1)\sum_{a'=2}^N(z_{a'}+z_{a'}^{-1})
=-q^{k/2}\frac{1}{I_{\rm F1}}\sum_{a'=2}^N(z_{a'}+z_{a'}^{-1}).
\label{positiveiw}
\end{align}
Here we have used the relation $f_{\rm vec}-1=-1/I_{\rm F1}$.
The $U(1)$ contribution,
\begin{align}
I_{U(1)}=\Pexp f_{\rm vec},
\end{align}
can be factored out,
and the index becomes
\begin{align}
I_{U(N),T_k}&=
I_{U(1)}
\frac{1}{(N-1)!}
\int\prod_{a'=2}^N\frac{dz_{a'}}{2\pi i z_{a'}}
\Pexp(i_W+i_{U(N-1)})
\nonumber\\
&=
I_{U(1)}\langle\Pexp(i_W)\rangle_{U(N-1)}.
\label{pexpiwiw}
\end{align}
In the large-$N$, large-$k$ limit,
the W-boson contributions decouple due to the factor $q^{\frac{k}{2}}$ in $i_W$.
As a result, we obtain the index
\begin{align}
\lim_{k\rightarrow\infty}I_{U(\infty),T_k}=
I_{U(1)}
I_{U(\infty)}=I_{\rm D3}I_{\rm sugra}.
\end{align}
Thus, the D3-brane index correctly reproduces
the bare 't Hooft line index in the large-$N$, large-$k$ limit.

We can also analytically calculate the complete finite-$k$ index in the large-$N$ limit.
Using $[\sum_az_a]_\lambda=p_\lambda(z)$ and (\ref{ppcorr}),
we obtain
\begin{align}
I_{U(\infty),T_k}
&=
I_{\rm D3}
\left\langle
\sum_\lambda\frac{1}{z_\lambda}\left[-\frac{q^{\frac{k}{2}}}{I_{\rm F1}}\sum_az_a\right]_\lambda
\sum_{\lambda'}\frac{1}{z_{\lambda'}}\left[-\frac{q^{\frac{k}{2}}}{I_{\rm F1}}\sum_az_a^{-1}\right]_{\lambda'}
\right\rangle_{U(\infty)}
\nonumber\\
&=
I_{\rm D3}
\sum_{\lambda,\lambda'}
\frac{1}{z_\lambda z_{\lambda'}}
\left[-\frac{q^{\frac{k}{2}}}{I_{\rm F1}}\right]_\lambda
\left[-\frac{q^{\frac{k}{2}}}{I_{\rm F1}}\right]_{\lambda'}
\left\langle
W_{p_\lambda}
\ol W_{p_{\lambda'}}
\right\rangle_{U(\infty)}
\nonumber\\
&=
I_{\rm D3}I_{\rm sugra}
\sum_\lambda
\frac{1}{z_\lambda}
\left[\frac{q^k}{I_{\rm F1}}\right]_\lambda
\nonumber\\
&=
I_{\rm D3}I_{\rm sugra}
\Pexp
\left[\frac{q^k}{I_{\rm F1}}\right]
\label{eq51}
\end{align}
In the first and last equalities, we used
the identity
\begin{align}
\Pexp f=\sum_\lambda\frac{1}{z_\lambda}[f]_\lambda.
\label{pexpidentity}
\end{align}
The factor $q^k/I_{\rm F1}$
appearing in (\ref{eq51})
is nothing but the D1-brane index (\ref{d1index}),
and we obtain the relation
\begin{align}
I_{U(\infty),T_k}
&=
I_{{\rm D3},k}
I_{\rm sugra}
\label{ikn}
\end{align}
where $I_{{\rm D3},k}$ is the tubular D3-brane index
with the D1-brane corrections included (\ref{id3kdef}).

%%%%%%%%%%%%%%%%%%%%%%%%%%%%%%%%%%%%%%%%
\section{Finite $N$ corrections}\label{finiten.sec}
So far, we have restricted our discussion to the large-$N$ limit.
In this section, we propose a giant graviton expansion
for the bare 't Hooft line index at finite $N$.
Our construction is based on the known giant graviton expansion
for Wilson line indices,
with fundamental strings replaced by D1-branes.
We first review the giant graviton expansions
in the absence of line insertions and in the presence
of Wilson lines associated with power-sum symmetric polynomials $p_\lambda$,
and then explain the necessary modifications.

On the gauge theory side, finite-$N$ corrections
are induced by trace relations.
The corresponding holographic objects are giant gravitons
\cite{McGreevy:2000cw,Mikhailov:2000ya}.
For the superconformal index,
finite-$N$ corrections can be
reproduced by including maximal giant gravitons wrapping internal three-cycles
\cite{Arai:2019xmp,Arai:2020qaj,Imamura:2021ytr,Gaiotto:2021xce}.
For the Schur index, we need to consider two BPS cycles,
namely the $R_x$-fixed and $R_y$-fixed loci in $S^5$.
We denote giant gravitons wrapping these cycles by ${\rm GG}_x$ and ${\rm GG}_y$,
respectively.
Each giant graviton wrapping one of these cycles
contributes a classical factor of $x^N$ or $y^N$,
respectively,
and they decouple in the large-$N$ limit.

\begin{figure}[htb]
\centering
\includegraphics{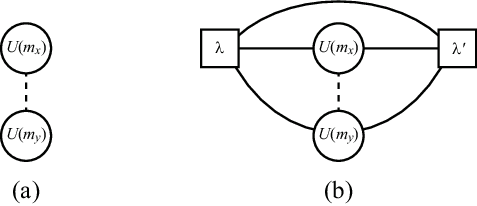}
\caption{Quiver diagrams for the giant graviton expansions
(a) without line operator insertions
and (b) with Wilson line insertions.}\label{quiver1.eps}
\end{figure}

In the absence of line insertions,
analytic expressions for the Schur index
are known \cite{Bourdier:2015wda,Hatsuda:2022xdv}.
It is reproduced by the giant graviton expansion \cite{Arai:2020qaj}:
\begin{align}
I_{U(N)}=I_{\rm sugra}\sum_{m_x,m_y=0}^\infty x^{m_xN}y^{m_yN}q^{m_xm_y}F_{m_x}^{{\rm GG}_x}F_{m_y}^{{\rm GG}_y}.
\end{align}
Each summand is the index of the gauge theory
realized on ${\rm GG}_x$ and ${\rm GG}_y$.
The corresponding quiver gauge theory is shown in Figure \ref{quiver1.eps} (a).
The blobs represent gauge groups on ${\rm GG}_x$ and ${\rm GG}_y$,
while the dashed edge represents bifundamental fields
arising from open strings stretched between
${\rm GG}_x$ and ${\rm GG}_y$.
Although the letter index for the
bifundamental fields depends on the $U(m_x)\times U(m_y)$ gauge fugacities,
its plethystic exponential
is a simple factor $q^{m_xm_y}$ independent of the
gauge fugacities.
We can take this factor outside the $U(m_x)\times U(m_y)$ integral,
and then,
the $U(m_x)$ and $U(m_y)$ integrals factorize.
Consequently,
the index of the theory
is the product of the three factors:
$F_{m_x}^{{\rm GG}_x}$ from $U(m_x)$ adjoint fields,
$F_{m_y}^{{\rm GG}_y}$ from $U(m_y)$ adjoint fields,
and $q^{m_xm_y}$ from the bifundamental fields.
$F_{m}^{{\rm GG}_x}$ and $F_{m}^{{\rm GG}_y}$ are related to the
index of the boundary theory by
\begin{align}
F_{m}^{{\rm GG}_x}=\sigma_xI_{U(m)},\quad
F_{m}^{{\rm GG}_y}=\sigma_yI_{U(m)},
\label{fxfy}
\end{align}
where $\sigma_x$ and $\sigma_y$ denote the following
changes of variables
\cite{Arai:2019xmp,Arai:2020qaj,Gaiotto:2021xce}:
\begin{align}
\sigma_x:(q,x,y)\rightarrow(y,x^{-1},q),\quad
\sigma_y:(q,x,y)\rightarrow(x,q,y^{-1}).
\end{align}

A giant graviton expansion
for the line operator index associated with $p_\lambda$
was investigated in \cite{Imamura:2024lkw,Beccaria:2024lbt,Imamura:2024zvw}.
The expansion is given by
\begin{align}
\langle W_{p_\lambda}\ol W_{p_\lambda'}\rangle_{U(N)}
&=I_{\rm sugra}\sum_{m_x,m_y=0}^\infty S_{N,\lambda,\lambda'}^{(m_x,m_y)}.
\label{gge0}
\end{align}
$S_{N,\lambda,\lambda'}^{(m_x,m_y)}$ is the contribution of
the gauge theory realized on ${\rm GG}_x$ and ${\rm GG}_y$, and
fundamental strings corresponding to the
line operator insertion.
The corresponding quiver diagram is shown
in Figure \ref{quiver1.eps} (b).
In addition to the two blobs and the dashed edge,
which describe the system without line insertions,
we have additional solid edges corresponding to the
inserted fundamental strings.
The squares labeled by $\lambda$ and $\lambda'$ represent the two ends of
strings at the AdS boundary with cycle types $\lambda$ and $\lambda'$.
Strings can connect them directly without ending on the giant gravitons,
or they can connect the AdS boundary to the giant gravitons.
The contribution
$S_{N,\lambda,\lambda'}^{(m_x,m_y)}$ 
for given values of $m_x$ and $m_y$ is given by
\begin{align}
S_{N,\lambda,\lambda'}^{(m_x,m_y)}
&=
q^{m_x m_y}
\sum_{\lambda=\lambda_0+\lambda_x+\lambda_y}
\sum_{\lambda'=\lambda'_0+\lambda'_x+\lambda'_y}
z_{\lambda_0}\delta_{\lambda_0,\lambda'_0}[I_{\rm F1}]_{\lambda_0}
\nonumber\\&
\times x^{m_xN}F^{{\rm GG}_x}_{m_x,\lambda_x,\lambda'_x}[I_{\rm F1}^{(x)}]_{\lambda_x+\lambda'_x}
\nonumber\\&
\times y^{m_yN}F^{{\rm GG}_y}_{m_y,\lambda_y,\lambda'_y}[I_{\rm F1}^{(y)}]_{\lambda_y+\lambda'_y}
\label{gge}
\end{align}
$\sum_{\lambda=\lambda_0+\lambda_x+\lambda_y}$ is the summation over all decompositions of
$\lambda$ into three partitions $\lambda_0$, $\lambda_x$, and $\lambda_y$.
Such a decomposition is obtained by assigning each part $\lambda_i$ to one of
$\lambda_0$, $\lambda_x$, and $\lambda_y$.
There are $3^{\ell(\lambda)}$ ways to decompose $\lambda$.
$\lambda_0$, $\lambda_x$ and $\lambda_y$ may be empty.
The same decomposition may occur multiple times,
and each occurrence is counted separately.
The multiplicity is given by
$z_\lambda/(z_{\lambda_0}z_{\lambda_x}z_{\lambda_y})$.
$\sum_{\lambda'=\lambda'_0+\lambda'_x+\lambda'_y}$ is defined in the same way.
The giant graviton indices $F_m^{{\rm GG}_{x/y}}$ in
(\ref{fxfy})
are replaced in (\ref{gge}) by
the corresponding line operator indices
on the giant gravitons
\begin{align}
F^{{\rm GG}_{x/y}}_{m,\lambda,\lambda'}
&=\langle W_{p_\lambda}\ol W_{p_{\lambda'}}\rangle_{U(m)}^{{\rm GG}_{x/y}}
=\sigma_{x/y}\langle W_{p_\lambda}\ol W_{p_{\lambda'}}\rangle_{U(m)}.
\end{align}
$I_{\rm F1}^{(x)}$ and
$I_{\rm F1}^{(y)}$ are the indices of the fluctuation modes
on a semi-infinite fundamental string connecting
GG$_{x/y}$ to the $AdS$ boundary.
They are given by\footnote{These differ from the definitions in
\cite{Imamura:2024zvw}.
We include the minus sign and the zero-point contributions $x^{-1/2}$ and $y^{-1/2}$
in $I_{\rm F1}^{(x)}$ and $I_{\rm F1}^{(y)}$.}
\begin{align}
I_{\rm F1}^{(x)}=-\frac{1}{x^{1/2}}\Pexp i_{\rm F1}^{(x)},\quad
I_{\rm F1}^{(y)}=-\frac{1}{y^{1/2}}\Pexp i_{\rm F1}^{(y)},
\label{iF1xy}
\end{align}
where the letter indices
\begin{align}
i_{\rm F1}^{(x)}=y-q,\quad
i_{\rm F1}^{(y)}=x-q,
\label{letterixy}
\end{align}
are obtained from $i_{\rm F1}$ in (\ref{letterf1})
by appropriate $\ZZ_2$ projections.
The overall minus signs in $I_{\rm F1}^{(x)}$ and $I_{\rm F1}^{(y)}$
are chosen so that
the expansion correctly reproduces the gauge theory results.
The factor $q^{m_x m_y}$ is the contribution from
open strings stretched between GG$_x$ and GG$_y$.
In the large-$N$ limit, the blobs in Figure \ref{quiver1.eps} (b) decouple,
and only the solid edge directly connecting two squares contributes to the index.
Its contribution is
\begin{align}
S_{\infty,\lambda,\lambda'}^{(0,0)}
&=z_{\lambda}\delta_{\lambda,\lambda'}[I_{\rm F1}]_{\lambda}
\label{gge00}
\end{align}
and (\ref{gge0})
reduces to (\ref{ppcorr}).

\begin{figure}[htb]
\centering
\includegraphics{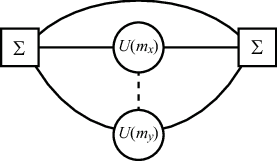}
\caption{Quiver diagram for the giant graviton expansion
of the bare 't Hooft line index.
The two gauge groups $U(m_x)$ and $U(m_y)$ are realized on
GG$_x$ and GG$_y$, respectively.
The boxes represent two antipodal points
on the tubular D3-brane at which D1-branes end.
The symbols $\Sigma$ indicate summations
over cycle types of D1-branes.}\label{quiver.eps}
\end{figure}

Now, let us return to the tubular D3-brane.
Although the tubular D3-brane and giant gravitons wrapping
the ${\rm GG}_x$ and ${\rm GG}_y$ cycles
do not intersect,
they can interact through D1-branes stretched along the diameter.
See Figure \ref{branes.eps}.
The factor $[I_{\rm D1}]_\lambda$ appearing in (\ref{ikn})
can be interpreted as the Wilson line correlation function
$\langle W_{p_\lambda}\ol W_{p_\lambda}\rangle_{\text{tubular D3}}$
on the worldvolume of the tubular D3-brane.
This is analogous to the line operator index
$\langle W_{p_\lambda}\ol W_{p_\lambda}\rangle_{U(\infty)}$,
which is expressed
in terms of $[I_{\rm F1}]_\lambda$ as shown in (\ref{ppcorr})
and (\ref{gge00}).
Let us generalize this to finite $N$ by introducing
giant gravitons.
When giant gravitons exist,
D1-branes can end on their worldvolumes,
and general configurations are described by the
quiver diagram shown in Figure \ref{quiver.eps},
which is essentially the same as Figure \ref{quiver1.eps} (b).
The blobs represent the gauge groups realized on
GG$_x$ and GG$_y$,
while the squares represent the
endpoints of D1-branes
on the tubular D3-brane.
Edges connecting them represent D1-branes.
The symbols $\Sigma$ in the squares indicate
the summations over cycle types of
D1-branes.

Motivated by the similarity between the brane configurations,
we propose the following giant graviton expansion at finite $N$:
\begin{align}
I_{U(N),T_k}
=I_{\rm D3}I_{\rm sugra}
\sum_{\lambda,\lambda'}
\frac{1}{z_\lambda z_{\lambda'}}
\sum_{m_x,m_y=0}^\infty
\wt S_{N-1,k,\lambda,\lambda'}^{(m_x,m_y)}.
\label{ggexp}
\end{align}
$\wt S_{N,k,\lambda,\lambda'}^{(m_x,m_y)}$
are defined by replacing
$I_{\rm F1}$,
$I_{\rm F1}^{(x)}$, and
$I_{\rm F1}^{(y)}$ in
$S_{N,\lambda,\lambda'}^{(m_x,m_y)}$
by the D1-brane contributions
$I_{{\rm D1},k}$,
$I_{{\rm D1},k}^{(x)}$, and
$I_{{\rm D1},k}^{(y)}$, respectively,
whose explicit forms are given below.
Unlike the fundamental string case,
D1-branes have finite energies,
and we need to sum up over
partitions $\lambda$ and $\lambda'$.
The weight factor
$1/(z_\lambda z_{\lambda'})$
is chosen so that in the large-$N$ limit
this reduces to 
(\ref{ikn}).

\begin{figure}[htb]
\centering
\includegraphics{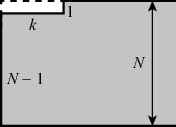}
\caption{Base space of the backreacted geometry for a tubular D3-brane,
showing the RR fluxes in different regions.}\label{geom.eps}
\end{figure}

Note that we replace the rank $N$ on the right-hand side
of (\ref{ggexp}) with $N-1$.
This is because the tubular D3-brane screens the
RR flux by one unit and the flux passing through
$S^5$ is different by this amount
between the central region and the asymptotic region
as seen in Figure \ref{geom.eps}.

We can perform the sums over partitions $\lambda$ and $\lambda'$ in (\ref{ggexp})
using the identity
(\ref{pexpidentity}),
and obtain
\begin{align}
I_{U(N),T_k}
&=I_{\rm D3}I_{\rm sugra}
\Pexp I_{\rm D1}
\sum_{m_x,m_y=0}^\infty
q^{m_x m_y}
x^{m_x(N-1)}
y^{m_y(N-1)}
\wt F^{{\rm GG}_x}_{m_x,k}
\wt F^{{\rm GG}_y}_{m_y,k},
\label{itkgge}
\end{align}
where
$\wt F^{{\rm GG}_x}_{m,k}$
is given by
\begin{align}
\wt F^{{\rm GG}_x}_{m_x,k}
&=\left\langle 
\Pexp\left[I_{{\rm D1},k}^{(x)}\tr(U^{-1})\right]
\Pexp\left[I_{{\rm D1},k}^{(x)}\tr(U)\right]
\right\rangle_{U(m_x)}^{{\rm GG}_x}\nonumber\\
&=\int dU\Pexp\left[\sigma_xf_{\rm vec}\chi_{\rm adj}+I_{{\rm D1},k}^{(x)}(\chi_f+\chi_{\ol f})\right],
\label{fmggx}
\end{align}
and
$\wt F^{{\rm GG}_y}_{m,k}$
is obtained from 
$\wt F^{{\rm GG}_x}_{m,k}$
by swapping $x$ and $y$.
We need to choose the integration contour
in (\ref{fmggx}) carefully.
An explanation for an analytic calculation of the integral is given in Appendix \ref{f2analytic.sec}.

$I_{{\rm D1},k}$ is given in (\ref{d1index}).
$I_{{\rm D1},k}^{(x)}$ and
$I_{{\rm D1},k}^{(y)}$
are contributions from D1-branes
stretched between the tubular D3-brane
and one of the giant gravitons.
The letter index $i_{\rm D1}^{(x)}$
is obtained by a $\ZZ_2$ projection
from (\ref{bulkbdr}).
The contribution of the bulk modes is
replaced by $i_{\rm F1}^{(x)}$
in (\ref{letterixy}).
For the boundary modes,
the $\ZZ_2$ projection leaves the contribution
$-i_{\rm F1}$ from one of the two boundaries.
As a result,
we obtain
\begin{align}
i_{\rm D1}^{(x)}=i_{\rm F1}^{(x)}-i_{\rm F1}=-x.
\end{align}
Similarly, we obtain $i_{\rm D1}^{(y)}=-y$.
Together with the classical factor $q^{k/2}$ and
the zero-point contributions, we obtain
\begin{align}
I_{{\rm D1},k}^{(x)}=q^{k/2}\frac{1-x}{x^{1/2}},\quad
I_{{\rm D1},k}^{(y)}=q^{k/2}\frac{1-y}{y^{1/2}}.
\label{positiveid1}
\end{align}

We choose overall plus signs
in (\ref{positiveid1})
unlike (\ref{iF1xy}).
This is fixed by requiring that the
leading giant graviton correction for a
tubular D3-brane with $k=1$ agree with the
corresponding contributions for the fundamental string.
Equation (\ref{gge}) gives the following contribution from $(m_x,m_y)=(1,0)$ to the fundamental
string:
\begin{align}
S^{(1,0)}_{N,(1),(1)}=x^NF_1^{{\rm GG}_x}I_{\rm F1}\left(1+\frac{(I_{\rm F1}^{(x)})^2}{I_{\rm F1}}\right),
\label{f1gg}
\end{align}
while the corresponding contribution in (\ref{itkgge}) to the tubular D3-brane is
\begin{align}
x^{N-1}I_{\rm D3}\Pexp I_{{\rm D1},1}\wt F_{1,1}^{{\rm GG}_x}
=x^{N-1}F_1^{{\rm GG}_x}I_{\rm F1}\int\frac{dz}{2\pi iz}\Pexp[I^{(x)}_{{\rm D1},1}(z+z^{-1})]
\label{d3gg}
\end{align}
We require that (\ref{f1gg}) and (\ref{d3gg}) agree.
Stripping off the common factors
$x^NF_1^{{\rm GG}_x}I_{\rm F1}$,
we are left with
\begin{align}
1+\frac{(I_{\rm F1}^{(x)})^2}{I_{\rm F1}}
=x^{-1}\oint\frac{dz}{2\pi iz}\Pexp[I^{(x)}_{{\rm D1},1}(z+z^{-1})]
\label{f1consistency}
\end{align}
This indeed holds for the sign choice in (\ref{positiveid1}).
The integrand of the right hand side in (\ref{f1consistency}) has
three poles at $z=0$, $z=y^{1/2}$, and $z=y^{-1/2}$ and
the integration contour encloses $z=0$ and $z=y^{1/2}$.
These two poles give the two terms
on the left hand side, respectively.

Equation (\ref{itkgge})
is one of the main proposals of this paper.
In the large-$N$ limit, it reduces to (\ref{ikn}).
In the large-$k$ limit at finite $N$, the right hand side becomes
the product of $I_{\rm D3}=I_{U(1)}$ and
the giant graviton expansion of $I_{U(N-1)}$,
correctly reproducing $I_{U(N),T_\infty}$.
We now test (\ref{itkgge}) for finite $N$ and $k$ by explicitly calculating
both sides and comparing the results.
Let $I_{U(N),T_k}^{(m\leq m_*)}$ denote the right-hand side
of (\ref{itkgge}) truncated to contributions with $m\equiv m_x+m_y\leq m_*$.
We calculate the differences
\begin{align}
\Delta I_{U(N),T_k}^{(m\leq m_*)}\equiv
I_{U(N),T_k}-I_{U(N),T_k}^{(m\leq m_*)},
\end{align}
up to order $t^{25}$
for $N=1,2,3,4,5$,
$k=1,2,3,4,5$, and
$m_*=0,1,2,3,4,5$.

As a concrete example,
let us present the results for $N=3$ and $k=2$.
The $t$-expansion of the line operator index calculated
on the gauge theory side is given by the following expression.
For simplicity, we present the result in the unrefined limit $u\to 1$.
\begin{align}
I_{U(3),T_2}&=
1+4 t+9 t^2+16 t^3+25 t^4+38 t^5+49 t^6+60 t^7+86 t^8+
\cdots
%100 t^9+107 t^{10}+162 t^{11}+172 t^{12}
%+146 t^{13}+275 t^{14}+268 t^{15}+164 t^{16}+470 t^{17}+360 t^{18}+114 t^{19}+821 t^{20}+390 t^{21}
%+t^{22}+1442 t^{23}+184 t^{24}-72 t^{25}+O(t^{\geq26})
\end{align}
By successively subtracting the giant graviton contributions
at each wrapping number,
we obtain the following results for $m_*=0,1,2,3$.
\begin{align}
\Delta I_{U(3),T_2}^{(m\leq0)}&=
-4 t^3-16 t^4-36 t^5-83 t^6-168 t^7-287 t^8-502 t^9-846 t^{10}-
\cdots
%1304 t^{11}-2056 t^{12}-3194 t^{13}
%-4644 t^{14}-6904 t^{15}-10185 t^{16}-14282 t^{17}-20494 t^{18}-29124 t^{19}-39802 t^{20}-55662 t^{21}
%-76820 t^{22}-103100 t^{23}-141254 t^{24}-190350 t^{25}+O(t^{\geq26})
\nonumber\\
\Delta I_{U(3),T_2}^{(m\leq1)}&=
9 t^8+36 t^9+76 t^{10}+180 t^{11}+364 t^{12}+614 t^{13}+1153 t^{14}+
\cdots
%1950 t^{15}+3029 t^{16}+5048 t^{17}
%+7741 t^{18}+11480 t^{19}+17812 t^{20}+25800 t^{21}+37084 t^{22}+54630 t^{23}+76252 t^{24}+107082 t^{25}+O(t^{\geq26})
\nonumber\\
\Delta I_{U(3),T_2}^{(m\leq2)}&=
-16 t^{15}-71 t^{16}-150 t^{17}-363 t^{18}-766 t^{19}-1262 t^{20}-
\cdots
%2438 t^{21}-4194 t^{22}-6436 t^{23}
%-11115 t^{24}-17106 t^{25}+O(t^{\geq26})
\nonumber\\
\Delta I_{U(3),T_2}^{(m\leq3)}&=
-20 t^{24}-46 t^{25}
-\cdots
%+O(t^{\geq26})
\end{align}
As the cutoff $m_*$ increases, the leading order of the discrepancy increases,
indicating that the expansion works as expected.
However, this behavior breaks down at $m_*=4$.
Without taking the unrefined limit,
the discrepancy $\Delta I_{U(3),T_2}^{(m\leq4)}$ is given by
\begin{align}
\Delta I_{U(3),T_2}^{(m\leq4)}&=
\frac{u^4}{(1-u^4)^2}t^{24}+\frac{1+u^8}{u(1-u^2)(1-u^4)}t^{25}+O(t^{\geq26})
\end{align}
Compared with the result for $m_*=3$,
the leading order in $t$ does not increase.
Furthermore, the coefficients in the $t$-expansion are not Laurent polynomials
in $u$ and have poles at $u=1$, making the unrefined limit ill-defined.
Similar behavior is observed for other values of $N$ and $k$,
with the expansion breaking down at $m_*=2k$.
Results for $N=1$ and $N=3$ for different values of $m_*$ and $k$ are shown in Table \ref{cn1results.tbl}.
\begin{table}[htb]
\caption{
Leading orders of
$\Delta I_{U(N),T_k}^{(m\leq m_*)}$ for $N=1$ (left) and $N=3$ (right).
An $\infty$ indicates that the coefficients in the $t$-expansion
are not Laurent polynomials in $u$, and that the unrefined limit ($u\to 1$)
is ill-defined.}\label{cn1results.tbl}
\centering
\small
\begin{tabular}{ccccccc}
($N=1$)\\
\hline
\hline
$m_*$ & $0$ & $1$ & $2$ & $3$ & $4$ & $5$ \\
\hline
$k=1$ & $t$ & $t^4$ & $t^4_\infty$ & $t^4_\infty$ & $t^4_\infty$ & $t^4_\infty$ \\
$k=2$ & $t$ & $t^4$ & $t^9$ & $t^{16}$ & $t^{16}_\infty$ & $t^{16}_\infty$ \\
$k=3$ & $t$ & $t^4$ & $t^9$ & $t^{16}$ & $t^{25}$ & $t^{\geq26}$ \\
$k=4$ & $t$ & $t^4$ & $t^9$ & $t^{16}$ & $t^{25}$ & $t^{\geq26}$ \\
$k=5$ & $t$ & $t^4$ & $t^9$ & $t^{16}$ & $t^{25}$ & $t^{\geq26}$ \\
\hline
\end{tabular}
\quad
\begin{tabular}{cccccc}
($N=3$) \\
\hline
\hline
$m_*$ & $0$ & $1$ & $2$ & $3$ & $4$ \\
\hline
$k=1$ & $t^3$ & $t^8$ & $t^8_\infty$ & $t^8_\infty$ & $t^8_\infty$ \\
$k=2$ & $t^3$ & $t^8$ & $t^{15}$ & $t^{24}$ & $t^{24}_\infty$ \\
$k=3$ & $t^3$ & $t^8$ & $t^{15}$ & $t^{24}$ & $t^{\geq26}$ \\
$k=4$ & $t^3$ & $t^8$ & $t^{15}$ & $t^{24}$ & $t^{\geq26}$ \\
$k=5$ & $t^3$ & $t^8$ & $t^{15}$ & $t^{24}$ & $t^{\geq26}$ \\
\hline
\end{tabular}
\end{table}

Furthermore, although the definition on the gauge theory side is unclear for
$N\leq0$, (\ref{itkgge}) is consistent with $I_{U(N),T_k} = 0$.
This is similar to the case of $N<0$ for the index without line insertion \cite{Gaiotto:2021xce}.
We show the results for $N=-1$ in Table \ref{nminus1.tbl}.
\begin{table}[htb]
\caption{
Leading orders of
$\Delta I_{U(N),T_k}^{(m\leq m_*)}$ for $N=-1$.
An $\infty$ indicates that the coefficients in the $t$-expansion
are not Laurent polynomials in $u$, and that the unrefined limit ($u\to 1$)
is ill-defined.
Some leading terms vanish in the unrefined limit $u\rightarrow1$.
This table shows the leading order before taking the limit.}\label{nminus1.tbl}
\centering
\begin{tabular}{cccccccc}
($N=-1$) \\
\hline
\hline
$m_*$ & $0$ & $1$ & $2$ & $3$ & $4$ & $5$ & $6$ \\
\hline
$k=1$ & $t^0$ & $t^0$ & $t^0_\infty$ & $t^0_\infty$ & $t^0_\infty$ & $t^0_\infty$ & $t^0_\infty$ \\
$k=2$ & $t^0$ & $t^0$ & $t^3$ & $t^8$ & $t^8_\infty$ & $t^8_\infty$ & $t^8_\infty$ \\
$k=3$ & $t^0$ & $t^0$ & $t^3$ & $t^8$ & $t^{15}$ & $t^{24}$ & $t^{24}_\infty$ \\
$k=4$ & $t^0$ & $t^0$ & $t^3$ & $t^8$ & $t^{15}$ & $t^{24}$ & $t^{\geq26}$ \\
$k=5$ & $t^0$ & $t^0$ & $t^3$ & $t^8$ & $t^{15}$ & $t^{24}$ & $t^{\geq26}$ \\
\hline
\end{tabular}
\end{table}

We do not yet have a clear understanding
of how to interpret the discrepancy at $m=2k$.
It may simply reflect
the breakdown of the approximation
due to the large curvature of the background spacetime
or the tubular D3-brane worldvolume.
Alternatively, if the discrepancy at $m=2k$ has a physical origin,
it may signal the appearance of new degrees of freedom.
Another possibility is that the integration contours used to calculate
the giant graviton contributions have not been chosen correctly.
Determining which of these possibilities is responsible
for the discrepancy is left for future investigation.

%%%%%%%%%%%%%%%%%%%%%%%%%%%%%%%%%%%%%%%%%%%%%%%%%%%%%%%%%%
\section{Multiple tubular D3-branes}\label{multiple.sec}
Let us consider a more general class of
bare 't Hooft line
operators with GNO charges of the form
\begin{align}
\vec m=(k_1^{v_1},k_2^{v_2},\ldots,k_p^{v_p},0^{N_0}),
\end{align}
where $k_1>k_2>\ldots>k_p>0$ are positive integers
in strictly decreasing order,
and $v_i$ are positive integers.
The multiplicities $v_i$ are arbitrary as long as the number of zeros,
\begin{align}
N_0=N-\sum_{i=1}^p v_i
\end{align}
is nonnegative.
We associate this GNO charge with
a configuration of concentric tubular D3-branes.
For each $i$, the pair $(k_i,v_i)$ corresponds to a stack of $v_i$ coincident tubular D3-branes,
each carrying $k_i$ units of flux on its worldvolume.
Since the problem associated with giant graviton wrapping numbers of order $k$
remains unresolved,
we first focus on cases in which D1-branes stretched between tubular D3-branes
and giant gravitons do not contribute to the index.

First, let us consider the case $k_p\gg 1$.
In other words, we take the limit in which all $k_i$ become large,
while the differences between them may remain finite.
On the gauge theory side,
the gauge group $U(N)$ is broken to
$U(v_1)\times U(v_2)\times\cdots\times U(v_p)\times U(N_0)$.
In the large-$k_i$ limit,
the W-bosons charged under $U(N_0)$ decouple, and the index (\ref{monformula})
reduces to
\begin{align}
I_{U(N),T}=I_{U(N_0)}\prod_{i=1}^p\int_{U(v_i)} dU_i
\Pexp i_{(1)},
\label{in0}
\end{align}
with the letter index
\begin{align}
i_{(1)}=
\sum_{i=1}^p f_{\rm vec}\chi_{\rm adj}(U_i)
+\sum_{i\neq j}q^{\frac{|k_i-k_j|}{2}}(f_{\rm vec}-1)\chi_f(U_i)\chi_{\ol f}(U_j).
\label{letter1}
\end{align}
This expression can be reproduced on the AdS side.
The factor $I_{U(N_0)}$ accounts for the contribution from
bulk supergravity modes and giant gravitons
in the central region,
where the flux number is reduced to $N_0$ by the screening effect
of the tubular D3-branes.
The letter index (\ref{letter1}) can be rewritten as
\begin{align}
i_{(1)}=\sum_{i=1}^pi_{\rm D3}\chi_{\rm adj}(U_i)
-\sum_{i<j}I_{{\rm D1},\frac{k_i-k_j}{2}}
(
\chi_f(U_i)\chi_{\ol f}(U_j)
+\chi_f(U_j)\chi_{\ol f}(U_i))
\label{letter1n}
\end{align}
The first term is the contribution from the
vector multiplets on the tubular D3-branes,
while the second term comes from D1-branes
stretched between two stacks of
tubular D3-branes labeled by $i$ and $j$.
The two terms in the bifundamental character correspond
to D1-branes stretched between the
north poles and between the south poles of the two stacks, respectively.
In the large-$k_i$ limit considered here,
D1-branes passing through the origin do not contribute to the index.
The D1-brane index $I_{{\rm D1},k}$ appearing in (\ref{letter1n}) is the same
as that for a diametral D1-brane in the single tubular D3-brane configuration.
This is because the positions of the two endpoints of a D1-brane
can be continuously varied while preserving supersymmetry,
and the letter index $i_{\rm D1}$ in (\ref{bulkbdr}) for the D1-brane fluctuation modes
is independent of the endpoint positions.
The only nontrivial issue is the negative overall sign of the second term
in (\ref{letter1n}).
Deriving this sign from first principles requires a careful analysis of the
ground state of the D1-brane.
Here, we simply choose the sign that reproduces the gauge theory result.

Next, let us consider the large-$N$ limit with finite $k_i$.
On the gauge theory side, the W-bosons charged under $U(N_0)$ no longer decouple.
We therefore replace $I_{U(N_0)}$ in (\ref{in0}) with
the following factor and move it inside the integrals over $U_i$:
\begin{align}
A=\int_{U(N_0)}dU_0 \Pexp i_{(2)}
\label{aint}
\end{align}
where the letter index $i_{(2)}$ is given by
\begin{align}
i_{(2)}
=f_{\rm vec}\chi_{\rm adj}(U_0)
+\sum_{i=1}^p
q^{\frac{k_i}{2}}(f_{\rm vec}-1)(
\chi_f(U_0)\chi_{\ol f}(U_i)
+\chi_f(U_i)\chi_{\ol f}(U_0)
).
\end{align}
As in the case of a single tubular D3-brane,
this can be rewritten in terms of correlation functions of Wilson lines
in the $U(N_0)$ theory.
We can therefore perform the $U_0$ integral in the large-$N_0$ limit
using (\ref{ppcorr}) and (\ref{pexpidentity})
and obtain
\begin{align}
A=I_{\rm sugra}\Pexp i_{(2)}',\quad
i_{(2)}'=
\sum_{i,j=1}^pI_{{\rm D1},\frac{k_i+k_j}{2}}
\chi_f(U_i)\chi_{\ol f}(U_j).
\end{align}
This can be interpreted as the contribution
from D1-branes
connecting the $i$-th and $j$-th stacks
of tubular D3-branes
and passing through the origin.
Note that the overall sign of this contribution is opposite
to that of the contribution from
D1-branes connecting tubular D3-branes without passing through the origin.
For $i=j$, these D1-branes stretch along a diameter
of the $S^2$ wrapped by the tubular D3-branes.

Combining these contributions,
we propose the following giant graviton expansion
for finite $N$ and finite $k_i$:
\begin{align}
I_{U(N),T}
&=I_{\rm sugra}\sum_{m_x,m_y}
x^{m_xN_0}
y^{m_yN_0}
q^{m_xm_y}
\nonumber\\&
\times\prod_{i=1}^p
\int_{U(v_i)}dU_i
\int_{U(m_x)}dU_x
\int_{U(m_y)}dU_y
\Pexp (i_{(1)}+i_{(2)}'
+i^{{\rm GG}_x}
+i^{{\rm GG}_y}),
\label{generalgg}
\end{align}
where 
$i^{{\rm GG}_{x/y}}$ are given by
\begin{align}
i^{{\rm GG}_{x/y}}
=\sigma_{x/y}f_{\rm vec}\chi_{\rm adj}(U_{x/y})
+\sum_{i=1}^p I_{{\rm D1},k_i}^{(x/y)}
(\chi_f(U_i)\chi_{\ol f}(U_{x/y})
+\chi_f(U_{x/y})\chi_{\ol f}(U_i)).
\label{iggxy}
\end{align}
The first and second terms in (\ref{iggxy})
are the contributions from the vector multiplet on the giant gravitons
and from D1-branes stretched between the giant gravitons and the tubular D3-branes,
respectively.
In the case of a single tubular D3-brane,
(\ref{generalgg}) reduces to (\ref{itkgge}).
Thus, the proposed expansion
suffers from the
same problem at large giant graviton wrapping numbers,
at least in this special case.

%%%%%%%%%%%%%%%%%%%%%%%%%%%%%%%%%%%%%%%%%%%%%%%%%%%%%%%%%%
\section{Conclusions and discussion}
In this paper, we have discussed line operator
indices for
a tubular D3-brane with $k$ units of electric flux on its worldvolume.
We first searched for Wilson line operators
whose indices agree with the index of the tubular D3-brane.
The attempt failed, and even if we extend the class of Wilson line operators
to include linear combinations of irreducible representations,
we cannot reproduce the tubular D3-brane index for $k\geq2$.
Assuming S-duality,
this implies that full 't Hooft line operators
cannot provide the desired holographic dual, either.
By `full', we mean that the monopole bubbling effect is included.
We found that in the large-$N$ limit the index of the bare 't Hooft line operator
with GNO charge $(k,0,\ldots,0)$ agrees with 
$I_{\rm sugra}I_{{\rm D3},k}$,
where $I_{{\rm D3},k}$ is the tubular D3-brane index with
D1-brane corrections included.

For finite $N$, we proposed the giant graviton expansion (\ref{itkgge}).
It works for small wrapping numbers $m<2k$.
However, it fails at $m=2k$.
It remains unclear whether this discrepancy
signals the appearance of new physical degrees of freedom
or arises from a problem with our calculation,
such as an inappropriate choice of integration contours.

We also extended our analysis to configurations
involving multiple concentric tubular D3-branes.
By including the contributions from D1-branes
stretched between the tubular D3-branes,
we reproduced the corresponding
bare 't Hooft line indices in the large-$N$ limit.
We further proposed a giant graviton expansion for these configurations at finite $N$.

Recently, the simple-sum and double-sum
giant graviton expansions for ${\cal N}=4$ $U(N)$ SYM
without line operator insertions have been proved analytically \cite{Huang:2026jko}.
It would be interesting to extend these proofs
to the case with line operator insertions studied in this paper.
Such an extension may also help clarify the origin of the discrepancy at $m=2k$.

Even if the problems at finite $N$ are resolved,
our understanding of the line operators
associated with tubular D3-branes will remain incomplete.
Although we have found agreement between
the bare 't Hooft line contribution and the
tubular D3-brane index,
the bare contribution alone does not, in general,
correspond to a complete physical line operator.
It would be interesting to understand why the D3-brane
fluctuation spectrum reproduces the bare contribution
and how the degrees of freedom associated with monopole bubbling
should be incorporated into the holographic description.
Brane realizations of monopole bubbling investigated in \cite{Brennan:2018yuj,Brennan:2018moe}
may provide a clue to addressing this issue.

The equality in (\ref{ssaa}) is a special case of the
invariance of the large-$N$ Wilson line index
under transposition of the Young diagram \cite{Hatsuda:2023imp}.
The limit in which all finite edge lengths $h_i$
and $v_i$ become large at fixed genus exhibits a different simplification:
the limiting index is independent of the individual edge lengths \cite{Hatsuda:2023imp,Hatsuda:2023iof}.
It would be interesting to understand
how these properties are realized in the holographic description.
Analyzing fluctuation modes on the corresponding
bubbling geometries may help
explain the equality in (\ref{ssaa})
and clarify how monopole bubbling is realized on the gravity side.

We leave these problems for future investigation.

\section*{Acknowledgments}
The work of Y.~I. was supported by JSPS KAKENHI Grant Number JP26K07103,
and the work of A.~S. was supported by JSPS KAKENHI Grant Number JP24KJ1105.

\subsection*{Statement on the use of AI}

AI tools were used to conduct preliminary analyses exploring
possible relations, to assist with the analytic calculations
presented in Appendix \ref{f2analytic.sec},
and to help prepare the manuscript.
All results have been independently verified by the authors,
who take full responsibility for the content of this paper.

\appendix
%%%%%%%%%%%%%%%%%%%%%%%%%%%%%%%%%%%%%%%%%%%%%%%%%%%%%%%%%%%%%%%%%%%%%%%%
%%%%%%%%%%%%%%%%%%%%%%%%%%%%%%%%%%%%%%%%%%%%%%%%%%%%%%%%%%%%%%%%%%%
\section{Analytic calculation of $\wt F_{m,k}^{{\rm GG}_x}$}\label{f2analytic.sec}
In this appendix we explain how to analytically perform the integrals in
$\wt F_{m,k}^{{\rm GG}_x}$.
We define
\begin{align}
(z;q)_\infty=\prod_{n=0}^\infty(1-zq^n),\quad
\theta(z;q)=(z;q)_\infty(q/z;q)_\infty.
\end{align}
The giant graviton index $\wt F_{m,k}^{{\rm GG}_x}$ can be obtained by
applying the  variable change $\sigma_x$ on the integral
\begin{align}
I_{m,k}=\frac{(q;q)_\infty^{2m}}{m!}
\oint\prod_{i=1}^m\frac{dz_i}{2\pi iz_i}\Pexp\left[(f_{\rm vec}-1)\sum_{i\neq j}\frac{z_i}{z_j}\right]\Pexp[i_{\rm D1}].
\label{integ0}
\end{align}
This integral can be evaluated analytically
using the Fermi-gas method 
developed in \cite{Hatsuda:2022xdv} and
extended to line defect correlators in \cite{Hatsuda:2023iwi}.

The letter index $i_{\rm D1}$ is
\begin{align}
i_{\rm D1}&=y^{\frac{k}{2}}(x^{\frac{1}{2}}-x^{-\frac{1}{2}})\sum_{i=1}^m(z_i+z_i^{-1}).
\end{align}
The integration contours are taken to be unit circles
in the region
\begin{align}
0<|y|,|x|<1.
\end{align}
After performing the integration,
we analytically continue the result to general values of $x$.
Using the Frobenius determinant identity,
we can rewrite 
(\ref{integ0}) as
\begin{align}
I_{m,k}
=\frac{C_m}{m!}
\oint\prod_{i=1}^m\frac{dz_i}{2\pi iz_i}\det_{i,j} K\left(\frac{z_i}{z_j}\right)\Pexp[i_{\rm D1}],
\label{imk1}
\end{align}
where $K(w)$ and $C_m$ are
\begin{align}
K(w)&=\frac{(q;q)_\infty^2\theta(-xw;q)}{\theta(-1;q)\theta(xw;q)},\nonumber\\
C_m&=\frac{\theta(-1;q)}{x^{m(m-1)/2}(q;q)^{2m}\theta(-x^m;q)}.
\end{align}
By Ramanujan's ${}_1\psi_1$ summation formula,
the kernel $K(w)$ admits the Laurent expansion
\begin{align}
K(w)=\sum_{n\in\ZZ}\frac{x^n}{1+q^n}w^n.
\end{align}
By applying this expansion and
the Cauchy-Binet formula
\begin{align}
\det_{i,j}\left(\sum_a A_i^a B_j^a\right)
=\sum_{a_1<\cdots<a_m}\det_{i,j}A_i^{a_j}\det_{i,j}B_i^{a_j}
\end{align}
to the determinant factor in (\ref{imk1}),
we obtain
\begin{align}
I_{m,k}
=\frac{C_m}{m!}
\sum_{n_1<\cdots<n_m}\prod_{i=1}^m\frac{x^{n_i}}{1+q^{n_i}}
\oint\prod_{i=1}^m\frac{dz_i}{2\pi iz_i}
\det [z_i^{n_j}]
\det [z_i^{-n_j}]
\Pexp[i_{\rm D1}]
\label{imk2}
\end{align}

In the absence of the factor $\Pexp[i_{\rm D1}]$,
the integral, including the factor $1/m!$,
evaluates to unity,
and we recover the known analytic expression
for the Schur index without line operator insertions
\cite{Hatsuda:2022xdv}.

When $\Pexp[i_{\rm D1}]$ is included,
the integral can still be evaluated
analytically by using the expansion
\begin{align}
\Pexp[i_{\rm D1}]=\prod_{i=1}^m\left(\sum_{n\in\ZZ}v_nz_i^n\right),
\end{align}
with the coefficients
\begin{align}
v_n=x^{-1}\delta_{n,0}+\frac{(1-x^{-1})(1-sx^{-1})}{1-s}s^{\frac{|n|}{2}},\quad
s=y^kx,
\end{align}
and the Andr\'eief identity
\begin{align}
\frac{1}{m!}\int \det_{i,j}f_i(z_j) \det_{i,j} g_i(z_j) \prod_{i=1}^m h(z_i)dz_i
=\det_{i,j}\int f_i(z)g_j(z)h(z)dz.
\end{align}
The result is
\begin{align}
I_{m,k}
=C_m
\sum_{n_1<\cdots<n_m}\prod_{i=1}^m\frac{x^{n_i}}{1+q^{n_i}}
\det[v_{n_i-n_j}].
\label{imk3}
\end{align}
Because the factor $\det[v_{n_i-n_j}]$ depends on $n_i$ through factors $s^{\pm n_i}$,
(\ref{imk3}) can be expressed as a linear combination of a finite number of functions of the form
\begin{align}
B(z_i;q)=\sum_{n_1<\cdots<n_m}\prod_{i=1}^m\frac{z_i^{n_i}}{1+q^{n_i}},
\end{align}
where each $z_i$ is one of $x$, $xs$, and $x/s$.
Once we have expressed 
$I_{m,k}$ in terms of the function $B(z_i;q)$,
we can analytically continue $I_{m,k}$
to $x\in\CC^\times$,
except at possible poles,
while
keeping $|q|<1$.
We can then calculate the $t$-expansion of
$\wt F_m^{{\rm GG}_x}=\sigma_xI_{m,k}$.

As examples, we show the first few terms in the $t$-expansion of $\wt F_{m,k}^{{\rm GG}_x}$ for $k=2$ and
$m=1,2,3,4,5$.
\begin{align}
\wt F_{1,2}^{{\rm GG}_x}&=
\frac{u^3}{1 - u^2}t
 + (1 - u^2) t^2
 + \left(\frac{1}{u^3} - u^3\right) t^3
 + \cdots,
%((-2 - 1/u^6 + 1/    u^4 + 1/u^2 + u^4 - u^6) t^4)/(-1 + u^2) +
\nonumber\\
\wt F_{2,2}^{{\rm GG}_x}&=
\frac{u^{10} (2 - u^2)}{(1 - u^2) (1 - u^4)}t^4
+ u^5 (2 - u^4) t^5
+\cdots,
% + \frac{((2 - 2 u^4 + 2 u^6 + u^8 - 2 u^10 - u^12 + 
%    u^16) t^6)}{( 1 - u^4)}
% + ((2 - 4 u^2 + 2 u^4 + u^8 - 2 u^10 + 4 u^12 - 4 u^14 + 
%    2 u^16 - u^20 + 2 u^22 - u^24) t^7)/(u^5 (-1 + u^2)^2)
\nonumber\\
\wt F_{3,2}^{{\rm GG}_x}&=
\frac{u^{21} (5 - 3 u^2 - 3 u^4 + 2 u^6)}{(1 - u^2) (1 - u^4) (1 -u^6)}t^9
%+\frac{u^{14} (5 + 5 u^2 + 3 u^4 - 5 u^6 - 6 u^8 - u^{10} + 2 u^{12} +  2 u^{14})}{(1 + u^2)(1 - u^6)}t^{10}
+\cdots,
\nonumber\\
\wt F_{4,2}^{{\rm GG}_x}&=
\frac{u^{36} (13 - 8 u^2 - 10 u^4 - u^6 + 5 u^8 + 7 u^{10} - 5 u^{12})}
{(1 - u^2)(1 - u^4)(1-u^6) (1 - u^8)}t^{16}
+\cdots,
% + ( u^27 (13 + 7 u^4 - 4 u^6 - 17 u^8 - 4 u^10 - 4 u^12 + 12 u^14 + 
%    7 u^16 + u^18 - 5 u^22) t^17)/(1 - u^6 - u^8 + u^14) -
\nonumber\\
\wt F_{5,2}^{{\rm GG}_x}&=
\frac{
u^{55}\left(
\begin{array}{c}
34 - 21 u^2 - 27 u^4 - 8 u^6 - 4 u^8 + 38 u^{10}
\\ - u^{12} + 
   7 u^{14} - 12 u^{16} - 18 u^{18} + 13 u^{20}
\end{array}
\right)}
{(1 - u^2) (1 -  u^4) (1 - u^6)(1 - u^8) (1 - u^{10})}t^{25}
+\cdots.
\end{align}

\end{document}